\documentclass[fleqn,usenatbib,useAMS]{mnras}

\usepackage{graphicx}
\usepackage{xcolor}

\newcommand{\fykred}[1]{#1}%
\newcommand{\fykold}[1]{#1}%
\newcommand{\fykrev}[1]{#1}%

\usepackage{amsmath}
\usepackage{amssymb}
\usepackage{booktabs}
\usepackage{lastpage}
\usepackage[T1]{fontenc}
\usepackage{newtxtext,newtxmath}
\hypersetup{hypertexnames=false,colorlinks=true,linkcolor=blue,citecolor=blue,urlcolor=blue}

\title[AT2018fyk and black-hole binarity]{Tidal disruption events as probes of supermassive black-hole binarity: the case of AT2018fyk}

\author[Chen et al.]{
Wei Chen$^{1,2,3}$,
Chris Done$^{1}$\thanks{Corresponding author. E-mail: chris.done@durham.ac.uk}, Erlin Qiao$^{2,3}$
and Zikun Lin$^{4}$\\
$^{1}$Centre for Extragalactic Astronomy, Department of Physics, Durham University, South Road, Durham, DH1 3LE, UK\\
$^{2}$Key Laboratory of Space Astronomy and Technology, National Astronomical Observatories, Chinese Academy of Sciences, Beijing 100101, China\\
$^{3}$School of Astronomy and Space Science, University of Chinese Academy of Sciences, Beijing 100049, China\\
$^{4}$Department of Astronomy, Xiamen University, Xiamen, Fujian 361005, People's Republic of China
}

\date{Accepted XXX. Received YYY; in original form ZZZ}
\pubyear{2026}

\newcommand{\ledd}{L_{\rm Edd}}
\newcommand{\mdotd}{\dot m}
\newcommand{\msun}{M_\odot}

\begin{document}
\label{firstpage}
\pagerange{\pageref{firstpage}--\pageref{LastPage}}
\maketitle

\begin{abstract}
Tidal disruption events (TDEs) can probe the quiescent black 
hole population in galactic nuclei. Some of these should be 
black hole binaries deriving from recent galaxy mergers, and a 
potential observational diagnostic is a mismatch between the
black-hole mass inferred from a disc-dominated X-ray spectrum 
and that expected from the host galaxy. We demonstrate 
explicitly that such a mismatch occurs in the TDE AT2018fyk.
This follows a fairly standard TDE spectral evolution, going from soft (disc-dominated) to harder (corona-dominated) states, but crucially there are XMM-Newton data of one of the soft  spectra which shows a very clean disc shape, with a clear break to a much weaker $\Gamma\sim 2$ tail. This spectrum cannot be fit with the smooth 
disc-coronal geometry often assumed for TDE. 
However, this spectral shape is common in accreting 
stellar-mass black holes, where
it provides the most robust constraints on the inner-disc scale.
We fit this TDE XMM spectrum with the phenomenological disc-corona models commonly used for the stellar mass black holes and show that these give a black-hole
mass of order $10^5\,\msun$, about 2.5 dex below the host-galaxy
$M_{\rm BH}$--$\sigma_*$ estimate of $10^{7.7\pm0.4}\,\msun$. We explicitly show that at the mass of $10^5\,\msun$, this TDE spectrum corresponds almost exactly to representative disc-dominated spectra from two accreting stellar mass black holes. We also fit this spectrum with the phenomenological disc plus warm corona plus hot corona models
often used for the accreting supermassive black holes in Active Galactic Nuclei (AGN). These can broadly fit at the much larger mass expected from the host galaxy, but the resulting spectra 
do not resemble those seen from similar mass and mass accretion rate AGN. This supports a
scenario in which the TDE in AT2018fyk occurred around the lower-mass member of an unresolved massive black-hole binary.
\end{abstract}


\section{Introduction}
\label{sec:introduction}

When a star passes close enough to a massive black hole, the tidal field can
tear it apart and some of the debris can return to the black hole
\citep{Hills1975,Rees1988,Phinney1989,Evans1989,Guillochon2013}. The resulting
tidal disruption event (TDE) offers a direct view of a newly formed accretion
flow \citep{Qiao2025Early12,Guo2026Light,Wu2026Bolometric}. X-rays are particularly useful because they arise close to the black hole
and can trace the inner optically thick disc and its coupling to a hot corona
\citep{Komossa2015,Gezari2021}. When the spectrum is disc dominated, its
temperature and luminosity constrain the characteristic emitting area and
hence the mass scale of the accreting black hole. Relativistic slim-disc
continuum fits have already provided mass and spin constraints in X-ray TDEs
\citep{Wen2020Continuum,Mummery2021Upper}.

TDEs may also reveal otherwise unresolved massive black-hole binaries. A
companion black hole can perturb the returning debris and produce interruptions or
modulations in the fallback rate \citep{Liu2009,Coughlin2017}. Three-body and
hydrodynamic calculations also predict enhanced encounter rates, structured
fallback curves and, in some cases, unbound debris as potential diagnostics of a massive unseen companion 
\citep{Darbha2018,CoughlinArmitage2018,Ryu2022Binary}. 

The TDE could occur on either one of binary pair of supermassive black holes, where the most massive component is designated as the primary and the other as the secondary. 
Newtonian scattering
calculations generally favour disruptions by the primary but for primaries above
a few $10^7\,\msun$, direct capture increasingly removes events
that would otherwise appear as full disruptions
\citep{Ryu2020Observable,Ryu2020Simulation,CoughlinNixon2022}. A lower-mass
secondary can then contribute a disproportionately large fraction of
detectable TDEs even when encounters with the primary remain more frequent.

This distinction motivates a second, complementary binary diagnostic. The
host-galaxy velocity dispersion is normally interpreted through a bulge
$M_{\rm BH}$--$\sigma_*$ relation and therefore constrains the dominant central mass
\citep{KormendyHo2013}. In contrast, a disc-dominated TDE spectrum measures the
black hole that is actually accreting the stellar debris. A difference between these mass scales is therefore expected if the TDE occurs on a lower-mass companion, though this mass difference needs to be sufficiently large compared to the 
intrinsic scatter expected in both $M_{\rm BH}$--$\sigma_*$ and disc continuum fitting
methods.

AT2018fyk is an unusually informative case. It was discovered in 2018 and
developed strong soft X-ray emission together with a harder component
\citep{Wevers2019AT2018fyk}. Long-term monitoring revealed rapid changes between
disc-dominated and harder X-ray states, followed by a sharp decline
\citep{Wevers2021Rapid3}. The source later re-brightened, motivating an
interpretation as a repeating partial TDE around a single black hole
\citep{Wevers2022Live1}. A second sharp decline strengthened the evidence 
for a repeating clock, potentially from
additional orbits of a partial TDE  \citep{Pasham2024A2}, but an alternative interpretation for these interruptions is perturbation by a massive black-hole companion
\citep{Wen2024AT2018fyk4}. They jointly fitted the Swift/XRT and XMM--Newton spectra with \texttt{Thcomp(slimd)} and derived a black hole mass of $M_{\rm BH}=2.7^{+0.5}_{-1.5}\times10^5\,\msun$. This is much lower than the mass of $10^{7.7\pm0.4}\,\msun$ predicted from the host galaxy's stellar velocity dispersion via
the $M_{\rm BH}$--$\sigma_*$ relation 
\citep{Wevers2020MSigma,Gultekin2009}. They suggested the TDE occurred around a
lower-mass secondary. From the time of the first accretion cut-off, they inferred a binary separation of $\sim6.7\times10^{-3}$~pc \citep{Wen2024AT2018fyk4}.

Here we refit the Swift/XRT and XMM--Newton spectra with the physically motivated slim
disc--corona model developed by \citet{Chen2026Slimdc}. In particular, these fits recover the same low black hole mass as in \citet{Wen2024AT2018fyk4}. However, we
identify one of the XMM-Newton spectra (hereafter XMM1) as giving a key test of the low black hole mass scenario. This high-signal-to-noise dataset shows the
spectrum is clearly dominated by a disc-like component, with convex curvature present in the data, but with an abrupt flattening at high energies to a 
weak, relatively flat hard X-ray tail 
($\Gamma\sim2$) which carries less than 1\% of the flux. Such spectra resemble the disk-dominated states of stellar-mass
black-hole X-ray binaries (XRBs) which are the only states where disc continuum fits reliably estimate the inner disc size scale \citep{Kubota2001,Done2007,Steiner2010}.
We show explicitly that this TDE spectrum matches the (mass scaled) XRB disc dominated data for the low black hole mass, while it does not match the AGN spectra at the higher expected host galaxy black hole mass. 

We assess the likelihood of disruption onto the secondary rather than the primary, and show that this is consistent with our system parameters as the primary black hole is massive enough that \fykrev{many} stellar encounters lead to direct \fykrev{capture} rather than disruption.
\fykrev{Direct capture by the primary may substantially suppress the rate of observable full disruptions, making the lower-mass secondary a plausible site for the observed TDE.}

Section~\ref{sec:data} describes the observations. Section~\ref{sec:method}
summarizes the spectral model and fitting procedure. Section~\ref{sec:spectral_evolution}
presents the \texttt{slimdc} fits and the Swift and XMM--Newton variability.
\fykred{Section~\ref{sec:xrb_comparison} compares XMM1 with
disc-dominated XRBs and discusses the implications for the coronal geometry. Section~\ref{sec:optxagnf_mass} tests an AGN based warm-Comptonized continuum
at the host-galaxy mass, and compares its extrapolation with the host-subtracted optical/UV data.}
Section~\ref{sec:discussion} discusses the binary interpretation, and Section~\ref{sec:conclusions} gives our conclusions.

\section{Observations and data preparation}
\label{sec:data}

Figure~\ref{fig:lightcurve} shows the long-term X-ray and UVW1
light curves, with the Swift/XRT stacking intervals and selected XMM--Newton
epochs marked. Early in the event, the UVW1 luminosity declines while the
X-rays brighten and vary strongly.

\subsection{Swift/XRT stacked spectra}

Swift followed AT2018fyk through its initial bright phase, the first decline,
the later rebrightening and the second low state. We use the X-Ray Telescope
(XRT; \citealt{Burrows2005}) observations, extracting source and background
spectra from the cleaned event lists with the HEASoft \texttt{extractor}
task and retaining event grades 0--12. Source events are selected from a
circular region of radius 30$^{\prime\prime}$, while background events are
selected from a concentric annulus with inner and outer radii of
60$^{\prime\prime}$ and 120$^{\prime\prime}$, respectively. We use the
corresponding redistribution matrices and ancillary response files.
The first eight stacks use
the time windows adopted by \citet{Wen2024AT2018fyk4}. For the later data we
retain observations with non-negative net counts, separate clusters divided by
gaps longer than 120 d, and co-add observations until a cluster contains at
least 50 source counts. This produces two further stacks and hence ten spectra,
s1--s10, spanning the date ranges listed in Table~\ref{tab:slimdc_fit}.

The base spectra are grouped to a minimum of three source counts per bin. To
avoid oversampling the higher-count spectra, s4, s5 and s6--s8 are regrouped to
minimum counts of 50, 25 and 10 per bin, respectively. The grouping information
and bad-channel flags are carried in the PHA files. We restrict every fit to
0.3--10 keV and reject all channels marked bad. The stack definitions contain
198 individual XRT observations in total; their summed exposures range from
10.3 to 63.2 ks for s1--s9 and are 37.0 ks for the sparsest, long-baseline s10
stack.

\subsection{XMM--Newton}

We use five EPIC-pn observations (\citealt{Struder2001}): ObsIDs 0831790201,
0853980201, 0911790601, 0921510101 and 0942560201, obtained on 2018 December 9,
2019 October 27, 2022 May 20, 2023 June 7 and 2024 May 16, respectively. Their
screened pn exposures are 23.1, 30.4, 6.5, 4.9 and 16.9 ks. These epochs sample
the early disc-dominated state, the harder bright state, the rebrightening and
the later low states.

We reduced the EPIC-pn data using version 22.1.0 of the XMM--Newton Science
Analysis System (SAS; \citealt{Gabriel2004}). We applied the good-time
intervals and selected events using \texttt{PATTERN<=4} and
\texttt{FLAG==0}. Source events were extracted from a circular region of
radius 30$^{\prime\prime}$, and background events from a source-free circle
of the same radius on the same CCD. Redistribution matrix files and ancillary
response files were generated with \texttt{rmfgen} and \texttt{arfgen},
respectively. The spectra were grouped with \texttt{specgroup}, requiring
at least 25 source counts per bin for the first three observations and three
counts per bin for the two late-time, low-count observations. We restrict
the analysis to 0.3--10 keV and reject channels marked bad.

\begin{figure*}
  \centering
  \includegraphics[width=0.96\textwidth]{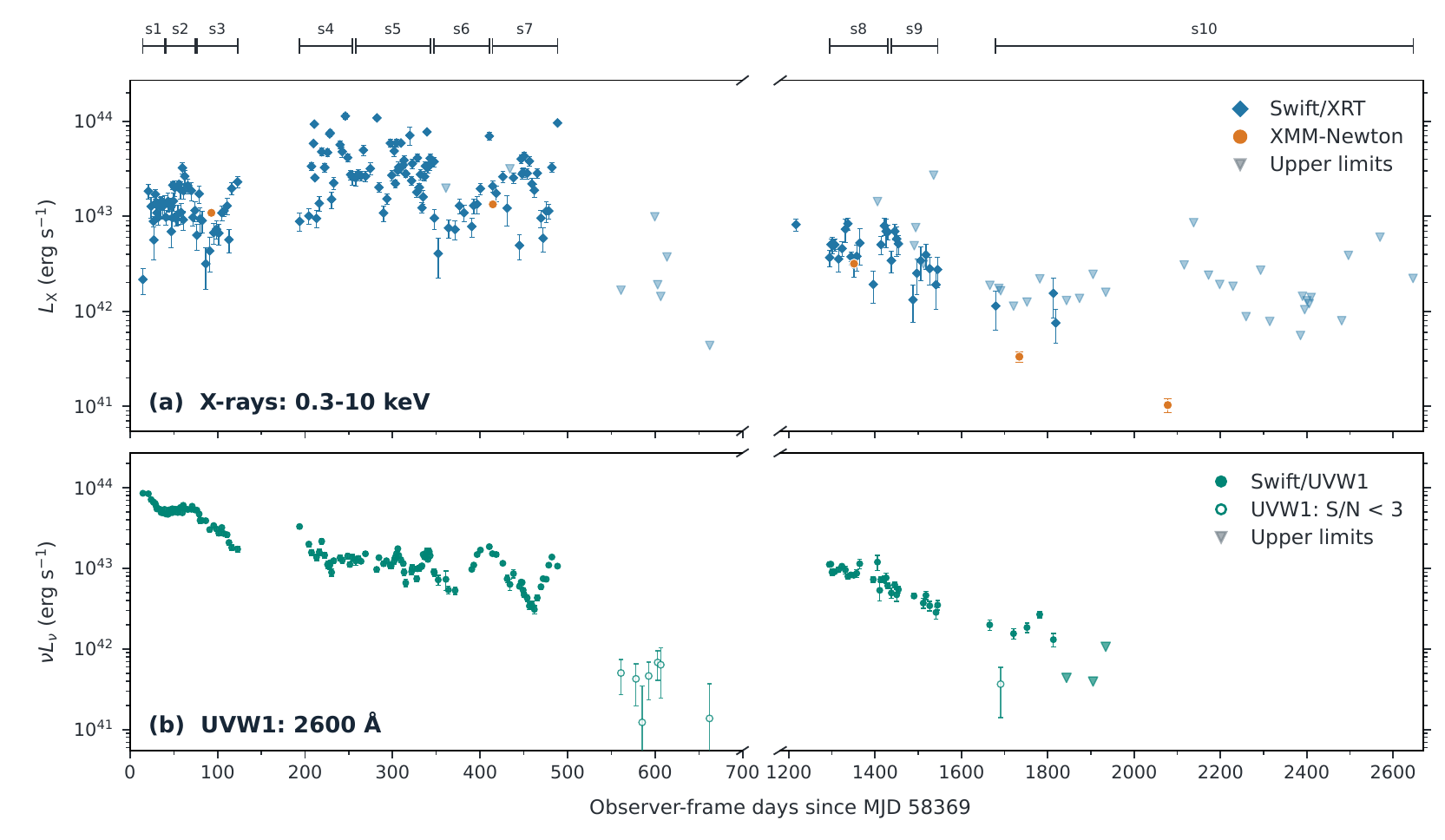}
  \caption{Long-term X-ray and UV light curves of AT2018fyk.
  (a) 0.3--10~keV luminosity from Swift/XRT (blue diamonds; pale triangles
  are upper limits) and XMM--Newton (orange circles). (b) Host-subtracted
  Swift/UVOT UVW1 luminosity, $\nu L_\nu$ at 2600~\AA, from
  \citet{Pasham2024A2}, corrected to $E(B-V)=0.020$
  (Appendix~\ref{app:host}). Filled and open circles have signal-to-noise
  ratios $\geq3$ and $<3$, respectively, and triangles are published upper
  limits. Bars above the panels mark the Swift stacks s1--s10. The usable
  published UVW1 data end at MJD~60303; the later gap is not a
  non-detection.}
  \label{fig:lightcurve}
\end{figure*}

\subsection[Optical and ultraviolet photometry]{\texorpdfstring{Optical and ultraviolet photometry}{Optical and ultraviolet photometry}}
\label{sec:ouv_data}

Fig.~\ref{fig:lightcurve}(b) shows the published Swift/UVOT UVW1
light curve of \citet{Pasham2024A2}, which is already corrected for the host
galaxy, rescaled to the Galactic reddening of $E(B-V)=0.020$ used here. For
the comparisons in Section~\ref{sec:optxagnf_mass}, we use one Swift/UVOT
orbit with all six filters within each of s2 and s5, and the OM $B$
photometry taken simultaneously with XMM1. We subtract the host galaxy in
each filter using the galaxy SED model of \citet{Wevers2021Rapid3}, as
detailed in Appendix~\ref{app:host}. We do not fit these data, but compare
them with the extrapolation of the X-ray fits. The residual light can
include reprocessed emission as well as that from the disc, so it is an
upper limit to the disc contribution.

\section{The slim disc--corona spectral model}
\label{sec:method}

We use the \texttt{slimdc} model as a physical description of the X-ray
continuum. The model consists of an optically thick slim disc and a hot thermal
corona. It combines the optically thick disc and advective slim-disc solutions
of \citet{Shakura1973} and \citet{Abramowicz1988} with a magnetically heated
disc--corona geometry \citep{Galeev1979,Haardt1991}. Magnetic buoyancy and
reconnection transfer part of the accretion power from the disc to the corona,
where soft disc photons are Comptonized
\citep{Liu2002,Liu2003,Liu2016,Cheng2020}. Radial advection is included, so the
model is applicable near and above the Eddington rate. Gas pressure, radiation
pressure, magnetic pressure, advection and coronal cooling are solved together.
The disc colour correction and radiative feedback between the disc and corona
are included in the emergent spectrum. The calculation extends earlier
disc--corona applications to TDEs
\citep{Mageshwaran2023Disk5,Chen2026The2}; full numerical details and grid tests
are given in the companion paper by \citet{Chen2026Slimdc}, which
develops the model and applies it to AT2021ehb.

The main parameters are the black-hole mass $M_{\rm BH}$, the Eddington-scaled
accretion rate $\mdotd=\dot M/\dot M_{\rm Edd}$,  defined assuming a Newtonian efficiency \fykold{$\eta=1/12$} so that 
$\dot M_{\rm Edd}=\ledd/(\eta c^2)$\fykred{, where $\ledd=4\pi GM_{\rm BH}\mu_{\rm e}m_{\rm H}c/\sigma_{\rm T}$ for solar composition ($X=0.70$, $Y=0.28$, $Z=0.02$, giving $\mu_{\rm e}=2/(1+X)=1.18$)}, together with the strength of the magnetic field, parameterized as 
\begin{equation}
  \beta = \frac{P_{\rm gas}+P_{\rm rad}}{P_{\rm mag}}.
  \label{eq:beta}
\end{equation}
Smaller $\beta$ corresponds to a stronger magnetic field and generally to a
larger fraction of power released in the corona. The  model assumes a smooth thermal corona with constant $\beta$ above the entire disc.

The model is calculated as a function of these three parameters, 
and at a reference distance of 
$D_0=300\,\mathrm{Mpc}$,
and stored as an 
additive table model
\texttt{slimdc.fits} for use in {\texttt xspec} over the parameter ranges 
listed in 
Table~\ref{tab:model_grid}. 

\begin{table}
\centering
\caption{Parameter grid of the \texttt{slimdc} table model.}
\label{tab:model_grid}
\begin{tabular}{lcccc}
\toprule
Parameter & Minimum & Maximum & Step & Number \\
\midrule
$\log(M_{\rm BH}/\msun)$ & 4.0 & 7.75 & 0.25 & 16 \\
$\log\mdotd$            & $-2.0$ & 3.0 & 0.25 & 21 \\
$\log\beta$             & $-2.0$ & 3.0 & 0.25 & 21 \\
\bottomrule
\end{tabular}
\end{table}

\section{Spectral fitting results with {\texttt slimdc}}
\label{sec:spectral_evolution}

We use XSPEC v12.15.1
\citep{Arnaud1996}, with \texttt{wilm} abundances and the \texttt{vern}
photoelectric cross-sections. 

The fit model is
\texttt{TBabs*atable\{slimdc.fits\}}.
We fix the column density at
$N_{\rm H}=1.15\times10^{20}\,\mathrm{cm^{-2}}$ and the source redshift at
$z=0.059$. For a flat cosmology with $H_0=70\,\mathrm{km\,s^{-1}\,Mpc^{-1}}$
and $\Omega_{\rm m}=0.3$, we adopt a luminosity distance
$D_{\rm L}=264\,\mathrm{Mpc}$
so the table-model normalization is fixed at
\begin{equation}
  N_{\rm tab}=\left(\frac{D_0}{D_{\rm L}}\right)^2
  =\left(\frac{300}{264}\right)^2 \simeq 1.29.
  \label{eq:table_norm}
\end{equation}

The black-hole mass is linked across all epochs within each instrument,
while the accretion rate and $\beta$ are allowed to vary between epochs.
\fykred{For Swift, the mass is determined from a joint fit to the three
disc-dominated stacks s1--s3 and is then fixed at this value for all ten
stacks.}

We fit the Swift and XMM--Newton samples separately because their sampling,
spectral resolution and count quality differ, and there can be cross-calibration issues. 
Table~\ref{tab:slimdc_fit} gives the formal $1\sigma$ XSPEC errors on $\dot m$, $\beta$ and the XMM mass.
The Swift mass interval corresponds to 90 per cent confidence for one
interesting parameter ($\Delta\chi^2=2.706$).

\begin{figure*}
  \centering
  \includegraphics[width=0.96\textwidth]{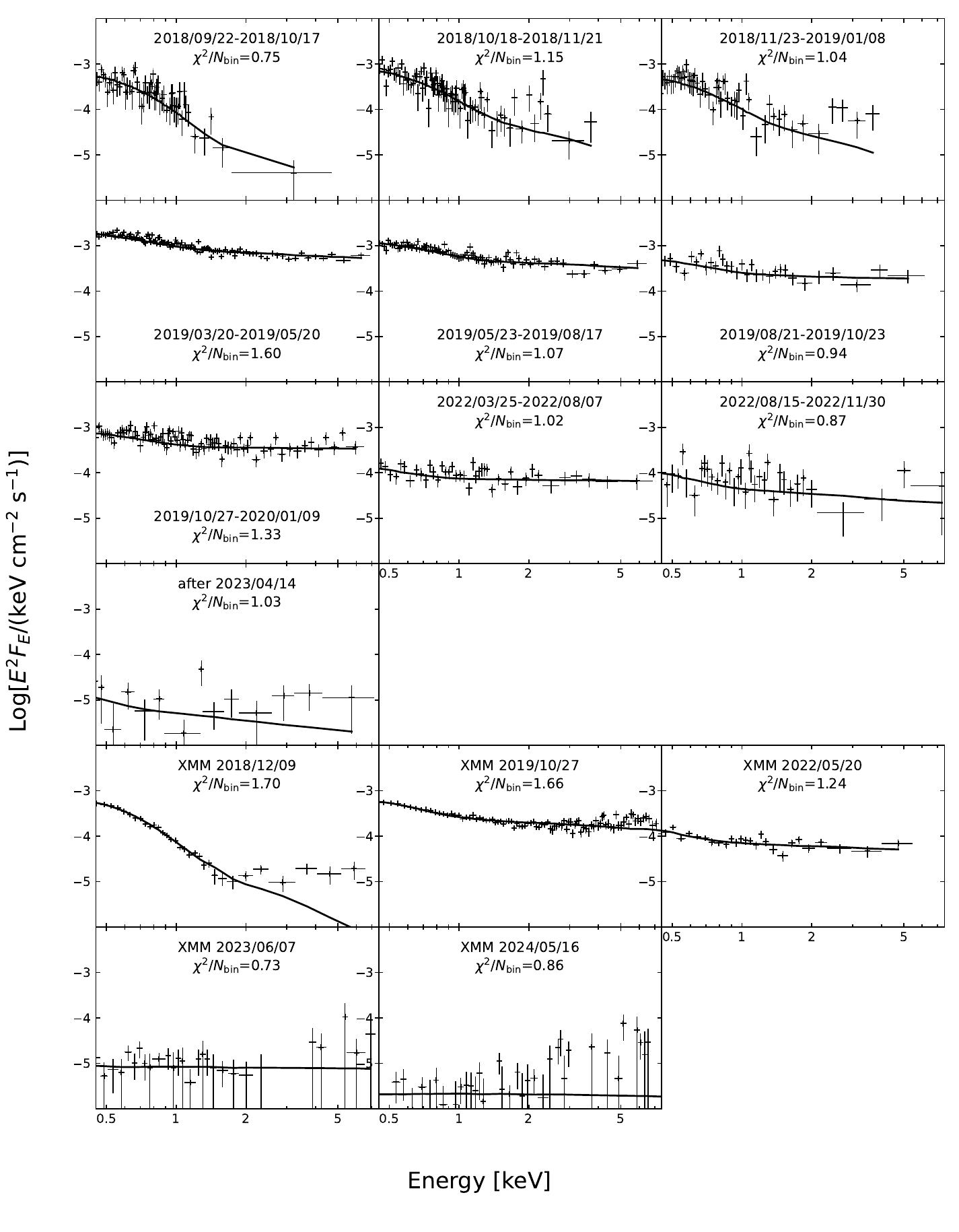}
  \caption{Unfolded 0.3--10~keV spectra of AT2018fyk with the
  best-fitting \texttt{slimdc} models for the Swift/XRT stacks s1--s10 (first
  ten panels) and the five XMM--Newton epochs (last five panels). Each
  panel shows 0.45--7.5~keV and gives $\chi^2/N_{\rm bin}$ for all fitted
  bins over 0.3--10~keV, as the joint fit does not assign
  degrees of freedom to individual spectra.}
  \label{fig:spectral_fits}
\end{figure*}

Figure~\ref{fig:spectral_fits} shows the ten Swift stacks and five selected
XMM--Newton spectra with the best-fitting \texttt{slimdc} models. The stacked Swift
spectra trace a broad transition from an early disc-dominated continuum to
harder spectra in which the corona contributes more strongly. The model also
follows the much fainter spectra after the rebrightening. The total Swift fit
statistic is \fykred{$\chi^2/{\rm d.o.f.}=786.75/663$}.

The XMM--Newton spectra provide a more demanding test because of their higher
signal-to-noise ratio. The joint fit gives \fykred{$\chi^2/{\rm d.o.f.}=334.08/241$}. The model
is not able to adequately fit the data in either the first or second epoch, but for different reasons. 

In the first epoch the issue is that there is a weak power law tail with $\Gamma\sim 2$ which emerges above an apparently very disc dominated continuum. 
This cannot be modeled by \texttt{slimdc} as this assumes a thermal Comptonising corona with constant $\beta$
across the entire disc. To get $\Gamma\sim 2$ across 1-10~keV  requires $\tau\sim 1$, but for this tail to be weak
requires $\tau\ll 1$. This mismatch implies that either the corona covers only a small radial range of the disc, or that the Comptonisation is non-thermal. 

The second epoch can be broadly fit by the model as the coronal emission is strong. However, the 
excellent statistics show further complexity in the spectrum which is not well modeled by a disc-corona continuum. Additional components such as complex absorption may be present, but this is beyond the scope of our study. 

The remaining XMM spectra also have fairly strong corona but are lower signal-to-noise so are better reproduced.  

\begin{table*}
\centering
\caption{Best-fitting parameters for the \texttt{slimdc} fits.}
\label{tab:slimdc_fit}
\normalsize
\setlength{\tabcolsep}{7pt}
\renewcommand{\arraystretch}{1.12}
\begin{tabular}{llcccc}
\toprule
Spectrum & Date & $M_{\rm BH}/(10^5\,M_\odot)$ & $\dot m$ (Edd) & $\beta$ & $\chi^2/N_{\rm bin}$ \\
\midrule
Swift 1 & 2018/09/22--2018/10/17 & \fykred{$1.25^{+0.44}_{-0.26}$} & \fykred{$2.00^{+0.22}_{-0.19}$} & \fykred{$329.3\pm121.7$} & \fykred{$51.78/69$} \\
Swift 2 & 2018/10/18--2018/11/21 & $=M_{\rm S}$ & \fykred{$3.37^{+0.43}_{-0.38}$} & \fykred{$143.3\pm19.8$} & \fykred{$105.51/92$} \\
Swift 3 & 2018/11/23--2019/01/08 & $=M_{\rm S}$ & \fykred{$1.60^{+0.18}_{-0.16}$} & \fykred{$140.3\pm29.9$} & \fykred{$68.94/66$} \\
Swift 4 & 2019/03/20--2019/05/20 & $=M_{\rm S}$ & \fykred{$25.2^{+2.0}_{-1.8}$} & \fykred{$10.08\pm0.81$} & \fykred{$193.80/121$} \\
Swift 5 & 2019/05/23--2019/08/17 & $=M_{\rm S}$ & \fykred{$9.26^{+0.48}_{-0.45}$} & \fykred{$12.13\pm1.29$} & \fykred{$107.16/100$} \\
Swift 6 & 2019/08/21--2019/10/23 & $=M_{\rm S}$ & \fykred{$2.76^{+0.33}_{-0.29}$} & \fykred{$9.18\pm5.18$} & \fykred{$34.85/37$} \\
Swift 7 & 2019/10/27--2020/01/09 & $=M_{\rm S}$ & \fykred{$5.31^{+0.24}_{-0.23}$} & \fykred{$5.64\pm1.71$} & \fykred{$123.49/93$} \\
Swift 8 & 2022/03/25--2022/08/07 & $=M_{\rm S}$ & \fykred{$0.83^{+0.08}_{-0.07}$} & \fykred{$7.24\pm3.46$} & \fykred{$48.96/48$} \\
Swift 9 & 2022/08/15--2022/11/30 & $=M_{\rm S}$ & \fykred{$0.43^{+0.05}_{-0.05}$} & \fykred{$28.8\pm11.3$} & \fykred{$35.76/41$} \\
Swift 10 & after 2023/04/14 & $=M_{\rm S}$ & \fykred{$0.072^{+0.021}_{-0.016}$} & \fykred{$75.8\pm44.6$} & \fykred{$16.50/16$} \\
\midrule
XMM 1 & 2018/12/09 & \fykred{$1.69^{+0.09}_{-0.09}$} & \fykred{$1.48^{+0.07}_{-0.07}$} & \fykred{$300.1\pm16.4$} & \fykred{$61.36/36$} \\
XMM 2 & 2019/10/27 & $=M_{\rm X}$ & \fykred{$2.14^{+0.12}_{-0.11}$} & \fykred{$16.94\pm0.69$} & \fykred{$166.39/100$} \\
XMM 3 & 2022/05/20 & $=M_{\rm X}$ & \fykred{$0.57^{+0.02}_{-0.02}$} & \fykred{$18.3\pm2.3$} & \fykred{$35.89/29$} \\
XMM 4 & 2023/06/07 & $=M_{\rm X}$ & \fykred{$0.073^{+0.023}_{-0.018}$} & \fykred{$0.1\pm1.4$} & \fykred{$24.67/34$} \\
XMM 5 & 2024/05/16 & $=M_{\rm X}$ & \fykred{$0.019^{+0.004}_{-0.003}$} & \fykred{$2.4\pm14.6$} & \fykred{$45.77/53$} \\
\bottomrule
\end{tabular}

\vspace{0.5em}
\parbox{\textwidth}{\footnotesize
\textit{Note.} The spectra were fitted with \texttt{TBabs*atable\{slimdc.fits\}}.
The Galactic column density was fixed at $N_{\rm H}=1.15\times10^{20}\ {\rm cm^{-2}}$,
the redshift at $z=0.059$, and the normalization at 1.29.
Masses are given in units of $10^5\,M_\odot$ and accretion rates in Eddington units,
$\dot m=\dot M/\dot M_{\rm Edd}$, with $\dot M_{\rm Edd}=L_{\rm Edd}/(\eta c^2)$ and \fykred{$\eta=1/12$}.
The Swift mass was fixed at \fykred{$M_{\rm S}=1.25^{+0.44}_{-0.26}\times10^5\,M_\odot$} from the s1--s3 fit.
The XMM spectra share \fykred{$M_{\rm X}=1.69^{+0.09}_{-0.09}\times10^5\,M_\odot$}.
The total fit statistics are $\chi^2/{\rm d.o.f.}=\fykred{786.75/663}$ for Swift and
\fykred{$334.08/241$} for XMM.
}
\end{table*}

\begin{figure*}
  \centering
  \includegraphics[width=0.98\textwidth]{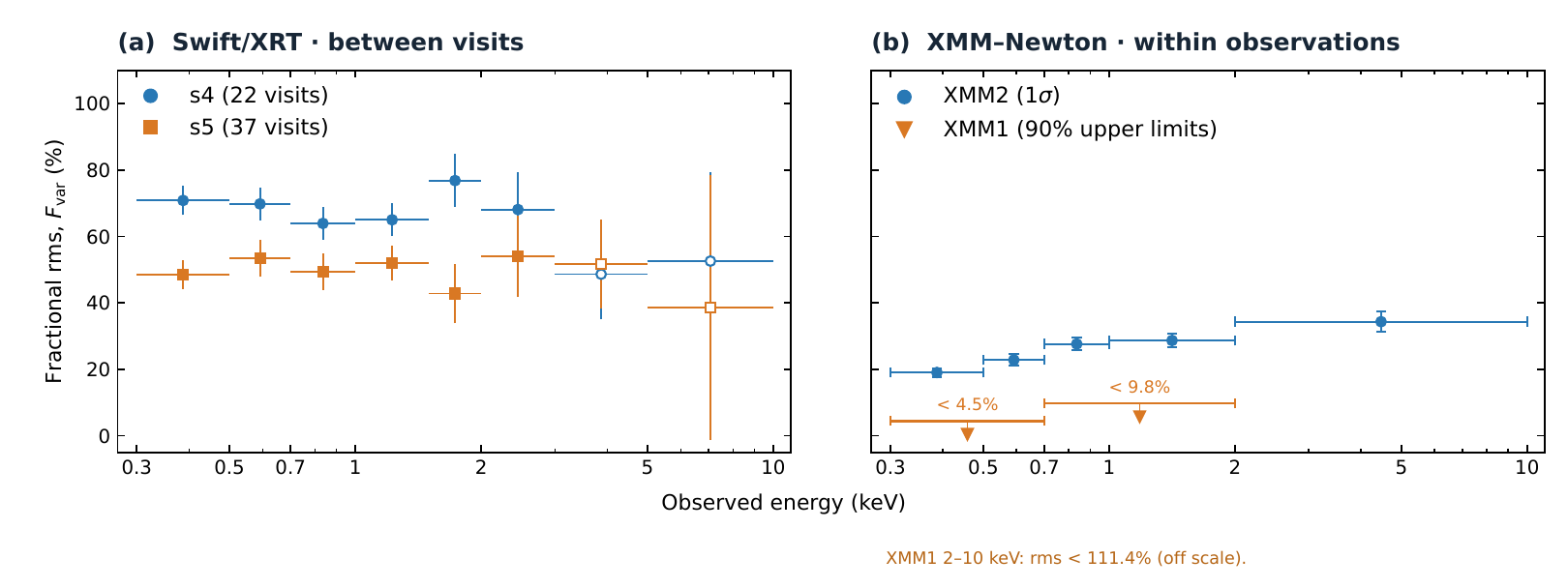}
  \caption{Fractional rms variability, $F_{\rm var}$, against
  energy. (a) Between the Swift/XRT visits within s4 (blue circles; 22
  visits) and s5 (orange squares; 37 visits), i.e.\ on time-scales of days.
  Open symbols are detected at less than $2\sigma$. (b) Within the
  XMM--Newton observations, in 500~s bins: XMM2 (blue circles) and
  90 per cent upper limits for XMM1 (orange arrows; the 2--10~keV limit of
  111.4 per cent is off scale). Error bars are $1\sigma$.}
  \label{fig:rms_comparison}
  \label{fig:swift_rms}
  \label{fig:xmm_rms}
\end{figure*}

\begin{figure*}
  \centering
  \includegraphics[width=0.96\textwidth]{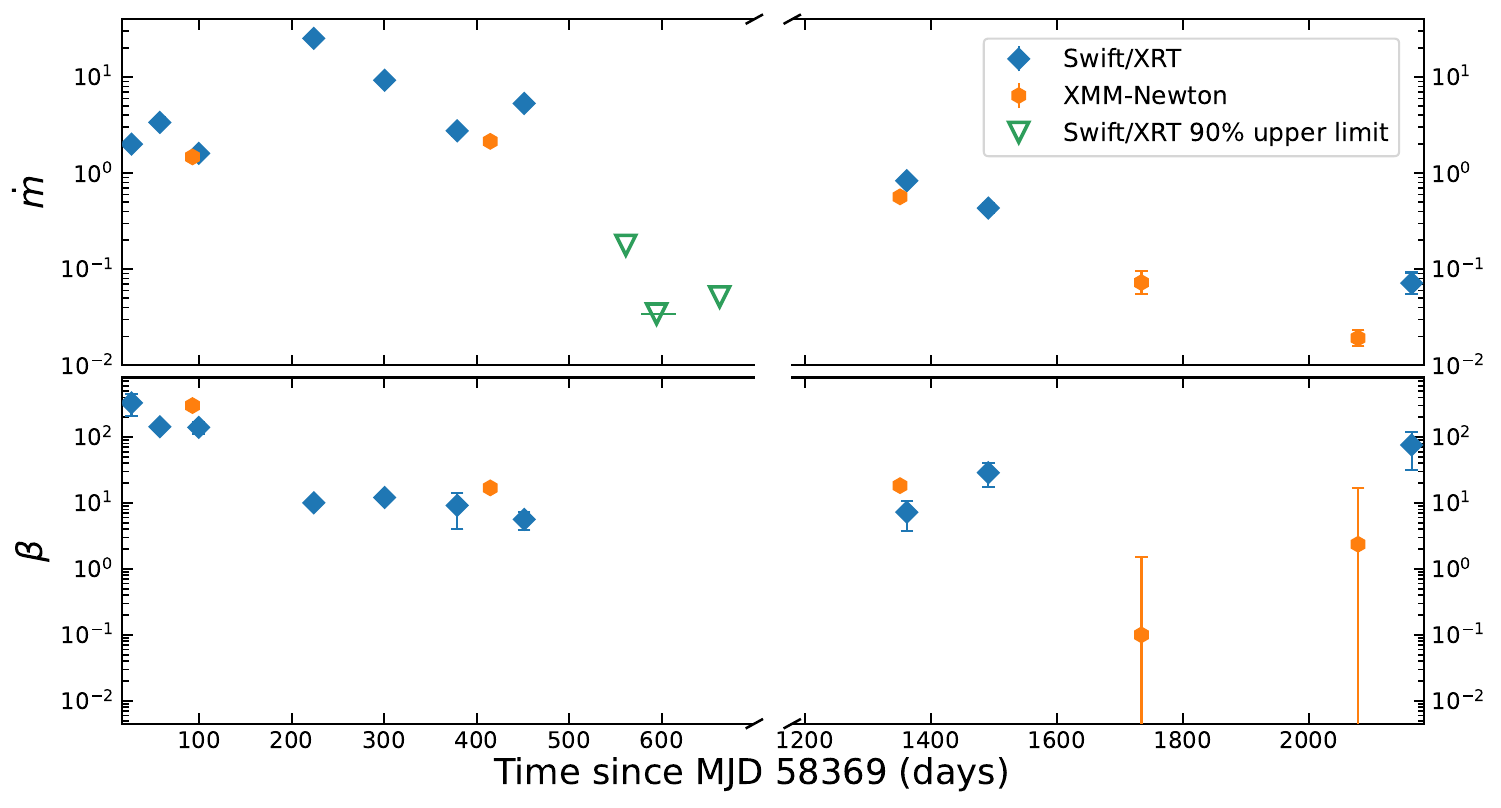}
  \caption{Evolution of the \fykold{fitted accretion rate (top)} and magnetic pressure
  parameter $\beta$ (bottom). Blue diamonds and orange hexagons show the Swift
  and XMM--Newton results, respectively. The error bars show the formal $1\sigma$ uncertainties. Open green triangles show
  90 per cent upper limits on $\dot m$ in the first X-ray dip, from the
  Swift/XRT count limits \citep{Kraft1991} scaled from the s7 fit at fixed
  spectral shape; the horizontal bar marks the seven visits combined on
  days 579--614. The time axis is broken between days 700 and 1180.}
  \label{fig:parameter_evolution}
\end{figure*}

\subsection{Parameter evolution}

The fitted accretion rate and $\beta$ are shown in
Figure~\ref{fig:parameter_evolution}.
Clearly both parameters are changing, with the outburst starting with high $\beta$ (weak corona), then switching to a much stronger corona after day 200. 

The accretion rate peaks at \fykred{$\mdotd\simeq25$} in s4 (day 224) and is more than two orders of magnitude lower
by s10. We do not fit a smooth decay law to these points. The fitted epochs do not sample the sharp drop in X-ray
flux between days $\sim$500 and 1200 (Fig.~\ref{fig:lightcurve}a), so any smooth curve through them would
overestimate the accretion rate there. This drop is clearly real rather than being produced by time dependent obscuration of the corona e.g. from a puffed up precessing inner disc  \citep{Middleton2025} as the UV (produced on larger size scales) also drops (see Fig.~\ref{fig:lightcurve}b).
\fykred{The Swift/XRT visits in the first dip, on days 561--663, are too faint
for spectral fitting, so Fig.~\ref{fig:parameter_evolution} shows 90 per cent
upper limits on their count rates \citep{Kraft1991}, converted to $\mdotd$
assuming the s7 spectral shape, i.e.\ with $\mdotd$ proportional to count rate.}

These changes in
$\mdotd$ and $\beta$ together explain the broad evolution: the declining
accretion rate lowers the luminosity, while stronger disc--corona coupling
increases the relative hard X-ray emission \citep[see also][]{Chen2026The2}. 

However, the use of the stacked spectra suppresses some of the shorter term variability. We examine this in more detail below.

\subsection{Swift/XRT variability on 2-3 day timescales}

We quantify the variability in each energy band with the
noise-corrected fractional rms,
$F_{\rm var}=\sqrt{S^2-\overline{\sigma_{\rm err}^{2}}}/\bar{x}$, where
$\bar{x}$, $S^2$ and $\overline{\sigma_{\rm err}^{2}}$ are the mean, sample
variance and mean squared measurement error
\citep{Vaughan2003ExcessVariance}. We use the
22 individual \fykold{observations} which were stacked to make s4 (mean spacing 2.9 days) and 37 s5 observations (mean spacing \fykold{2.4} days) in eight bands between 0.3 and 10~keV,
converting background-subtracted rates to absorbed fluxes with each visit's
response and the mean spectral shape of its stack, and retaining
non-positive net counts. 

Below 3~keV, s4 and s5 vary by $F_{\rm var}\approx64$--77 and
43--54 per cent between visits, with little energy dependence across the
change from the softer to the harder component near 1~keV
(Fig.~\ref{fig:rms_comparison}(a)). This is consistent with the two
components changing approximately together, which the quasi-steady fits represent as
changes in the effective $\dot m$ at constant $\beta$  (Section~\ref{sec:quasi_steady}). Thus this shows that the model requires changes in the overall mass accretion rate on timescales of a few days or less \citep[e.g.][]{Lin2026QPO}. 

\subsection{XMM variability on minute timescales}
\label{sec:xmm_rms}

XMM1 and XMM2 have sufficient signal to noise that they can probe faster variability, within a single observation. 
\fykred{We use background-subtracted EPIC-pn light curves in 500~s bins
within continuous good-time intervals, giving 44 and 56 bins (22 and
28~ks) for XMM1 and XMM2. We derive the errors and 90 per cent upper
limits on $F_{\rm var}$ from simulated light curves with lognormal
variability and Poisson noise.} 

The rms spectra for these two observations are shown in Fig.~\ref{fig:rms_comparison}(b). There is no significant variability in XMM1 on these timescales, showing that this spectrum is consistent with being constant on timescales of less than a day. These upper limits on variability are quite constraining at low energies where the statistics are good, with less than 4.5 and 9.8 per cent rms variability in the 0.3--0.7 and 0.7--2~keV bands, respectively. However, the much lower count rate above 2~keV 
gives a much larger upper limit of 111.4 per cent, which
is not at all restrictive, so is not shown on the figure. 

Instead, in XMM2, $F_{\rm var}$ is always significantly detected, rising from $(19.1\pm1.3)$ per cent at
0.3--0.5~keV to $(34.4\pm3.1)$ per cent at 2--10~keV
(Fig.~\ref{fig:rms_comparison}(b)). 
This behaviour 
resembles that seen in X-ray binaries, where spectra which make a transition from disc to corona show 
little or no variability on fast timescales in the disc component, compared to fairly high and constant variability in the coronal component. The change in rms with energy is then due to the spectral change from disc at low energy 
to corona at high energy 
\citep{Done2007}. In this picture, the \fykred{lack of variability in XMM1 is just as expected for a spectrum
dominated by the disc, while XMM2 has a much stronger corona (lower $\beta$;
Fig.~\ref{fig:parameter_evolution}), which contributes at all energies and
increasingly so at higher energies. XMM1 then looks like an XRB soft state,
and we compare it directly with XRB spectra in Section~\ref{sec:xrb_comparison}.}

\subsection[Mass of the accreting black hole]{\texorpdfstring{Mass of the accreting black hole}{Mass of the accreting black hole}}
\label{sec:mass}

The most surprising \fykred{result} is that the model fits give 
\fykred{$M_{\rm BH}=(1.25^{+0.44}_{-0.26})\times10^5\,\msun$ (Swift s1--s3, 90 per cent confidence) and
$(1.69\pm0.09)\times10^5\,\msun$ (XMM, $1\sigma$). The best fits differ by
0.13~dex. We quote the two masses separately, since the instruments sample different epochs.}

\fykred{The mass is set mainly by the disc-dominated spectra (s1--s3 and
XMM1), as their temperature and luminosity fix the emitting area of the
inner disc; the corona-dominated spectra constrain it less. It also
depends on the assumed spin, inclination, relativistic effects, colour
correction and coronal geometry \citep{Wen2020Continuum}. Both fits use
the same model, distance and absorption, so their agreement does not test
these systematics.}

This result is close to the secondary mass
$2.7^{+0.5}_{-1.5}\times10^5\,\msun$ inferred by
\citet{Wen2024AT2018fyk4}, but it is surprising as it 
is far below the host-galaxy
$M_{\rm BH}$--$\sigma_*$ estimate of $10^{7.7\pm0.4}\,\msun$
derived from the host velocity dispersion by \citet{Wevers2020MSigma} using
the calibration of \citet{Gultekin2009}. The difference is about 2.5 dex, or a
factor of several hundred. 

This motivates testing whether the observed spectra can also be
described at the host-galaxy mass.

\begin{figure*}
  \centering
 \includegraphics[width=0.92\textwidth,trim=0bp 5bp 0bp 16bp,clip]{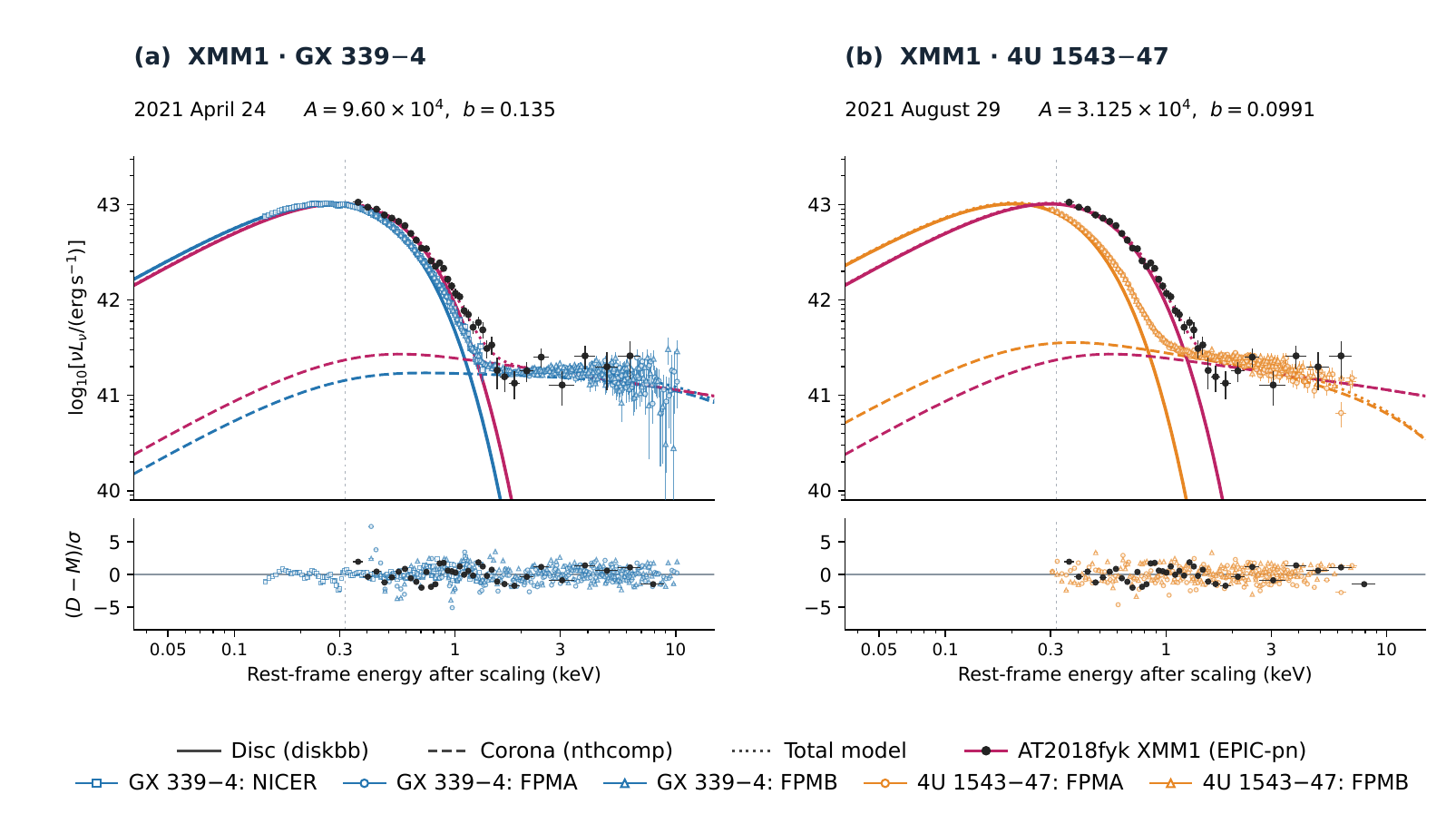}
 \caption{XMM1 (black points; magenta curves) compared with the
 soft states of GX~339$-$4 on 2021 April 24 (left, blue) and 4U~1543$-$47
 on 2021 August 29 (right, orange), scaled to the TDE mass and disc
 luminosity with equation~\eqref{eq:xrb_transform}
 (Section~\ref{sec:xrb_scaling}); the peak energies are not adjusted
 separately. Solid, dashed and dotted curves show the disc, Comptonization
 and total model. The XRB totals include reflection and an Fe line; for
 4U~1543$-$47 the points and total include its broad absorber, but the
 disc and Comptonization curves do not. Points are unfolded and corrected
 for Galactic absorption and cross-normalization; open squares, circles
 and triangles are NICER, NuSTAR FPMA and FPMB. Grey lines mark the lower
 end of the XMM1 band; curves outside the observed bands are
 extrapolations. Lower panels show the residuals, $(D-M)/\sigma$.}
 \label{fig:xmm1_gx_comparison}
\par\vspace{12pt}
  \includegraphics[width=0.92\textwidth,trim=0bp 5bp 0bp 16bp,clip]{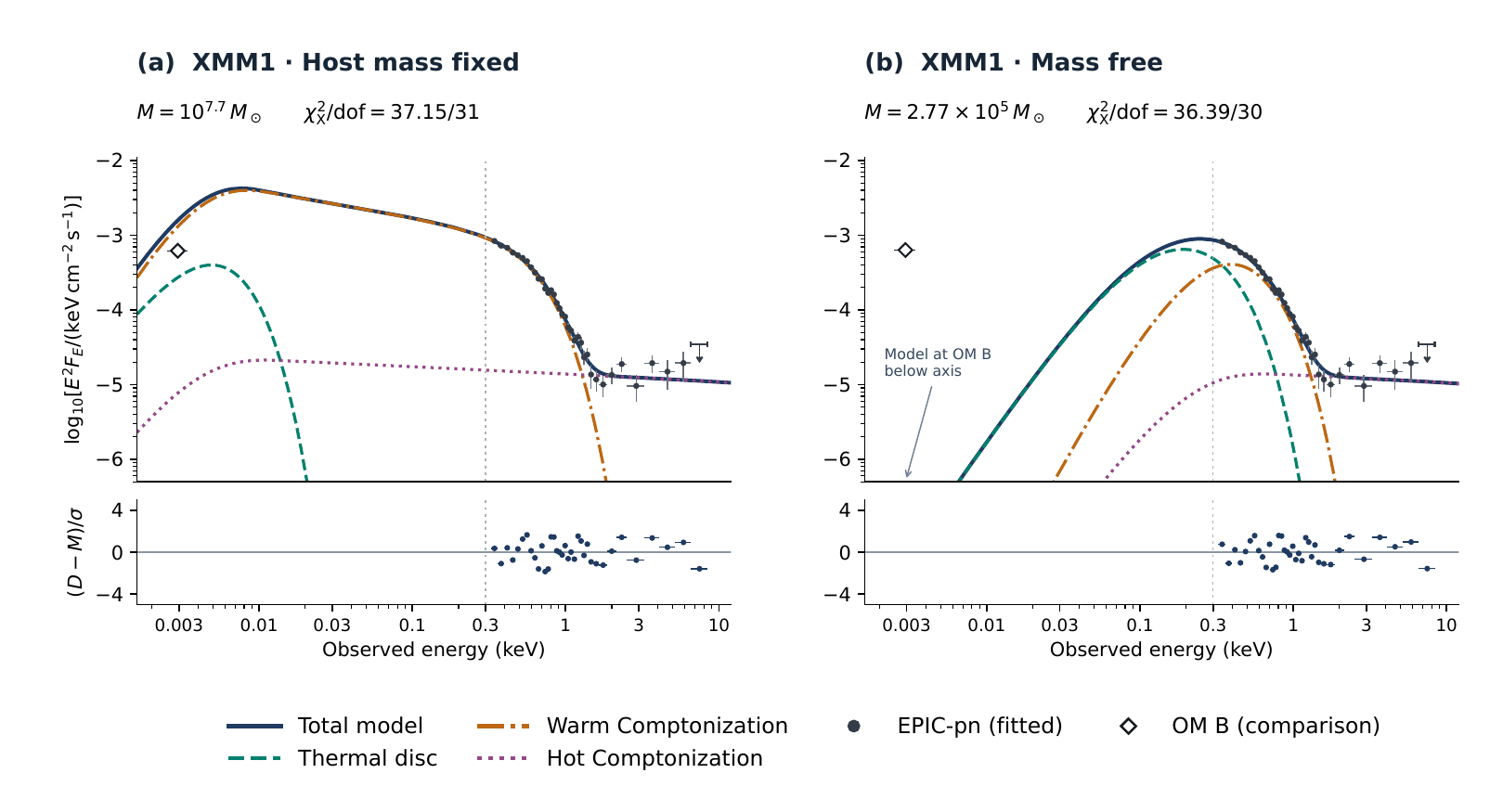}
  \caption{XMM1 fitted with \texttt{optxagnf} over 0.3--10~keV,
  (a) at the host-galaxy mass, $10^{7.7}\,\msun$, and (b) with the mass
  free, both with $\Gamma=2.1$ and $\log(r_{\rm out}/r_g)=2.1$. Lines show
  the total model (solid), disc (dashed), and warm (dot-dashed) and hot
  (dotted) Comptonization. The host-subtracted OM $B$ point (open diamond)
  is not fitted; in (b) the model lies below the plotted range at this
  energy. Data are unfolded and corrected for Galactic absorption and
  reddening; lower panels show the X-ray residuals.}
  \label{fig:optxagnf_mass}
\end{figure*}

\section{Comparison with disc-dominated X-ray binaries}
\label{sec:xrb_comparison}

\fykred{XMM1 is the cleanest of the disc-dominated spectra which set the
mass: a strongly curved thermal continuum with a weak $\Gamma\sim2$ tail.
This is the characteristic shape of the soft state in black-hole XRBs,
where disc continuum fits give the most reliable inner-disc size scale
\citep{Kubota2001,Done2007,Steiner2010}. We therefore compare XMM1
directly with soft-state spectra of GX~339$-$4 and 4U~1543$-$47
\citep{Done2007,Kolehmainen2010,Kolehmainen2011}, scaled by mass and disc
luminosity, before testing the host-galaxy mass in
Section~\ref{sec:optxagnf_mass}.}

\subsection{Spectral selection and decomposition}
\label{sec:xrb_decomposition}

\fykred{For GX~339$-$4 we use the soft-state observation on 2021 April 24,
Epoch~5 of \citet{Dhaka2026}: NuSTAR ObsID~90702303013 (FPMA and FPMB,
20.1 and 20.7~ks, fitted over 3--79~keV, with $120$~arcsec source and
background regions) and NICER ObsID~4133010131 (2.04~ks, 1--10~keV), with
free cross-normalization constants. Their common good time is only about
91~s, so variability between the full exposures may affect the joint
decomposition. For 4U~1543$-$47 we use NuSTAR alone, ObsID~90702326008 on
2021 August 29 (FPMA and FPMB, 3--79~keV, with a free cross-normalization
constant). Of our fits to eleven NuSTAR epochs of this source, it gives
the closest continuum match to XMM1 after scaling, judged by the
root-mean-square logarithmic difference over 0.6--5~keV.}

\fykred{We fit all three spectra with \texttt{TBabs*(diskbb+nthcomp)},
linking the seed-photon temperature to $T_{\rm in}$ and fixing
$kT_{\rm e}=100$~keV as a comparison assumption. For XMM1 we keep the
absorption used above. For the XRBs we add \texttt{reflect} and a Gaussian
Fe line, with $N_{\rm H}$ free for GX~339$-$4 and fixed at
$4.5\times10^{21}\,\mathrm{cm^{-2}}$ for 4U~1543$-$47, whose broad
absorption structure we describe with \texttt{gabs}
\citep{Prabhakar2023DiscWind}. The fits give $kT_{\rm in}=0.119$~keV and
$\Gamma=2.32$ for XMM1 ($\chi^2/\mathrm{d.o.f.}=46.9/32$), 0.827~keV and
2.06 for GX~339$-$4 (722.4/497), and 0.869~keV and 2.34 for 4U~1543$-$47
(424.6/279). Both XRB fits leave residual features, so we use these
decompositions only to compare the broad continua.}

\subsection{Mass-linked spectral scaling}
\label{sec:xrb_scaling}

At fixed colour correction and dimensionless disc geometry,
\begin{equation}
 L_{\rm disc,iso}\propto M^2 T_{\rm in}^4,
 \label{eq:xrb_disc_scaling}
\end{equation}
where $L_{\rm disc,iso}=4\pi D^2F_{\rm disc,bol}$ is the isotropic-equivalent
bolometric luminosity of the fitted \texttt{diskbb} component. For either
XRB, with $\mu=M_{\rm TDE}/M_{\rm XRB}$ and
$A=L_{\rm disc,iso}^{\rm XMM1}/L_{\rm disc,iso}^{\rm XRB}$, the transformation
is
\begin{equation}
 E'=bE,\qquad (\nu L_\nu)'=A(\nu L_\nu),\qquad
 b=\left(\frac{A}{\mu^2}\right)^{1/4}.
 \label{eq:xrb_transform}
\end{equation}
\fykred{We adopt $M_{\rm GX}=10\,\msun$ and $D_{\rm GX}=8$~kpc,
$M_{\rm 4U}=9.4\,\msun$ and $D_{\rm 4U}=7.5$~kpc, and for the TDE the XMM
\texttt{slimdc} mass, $M_{\rm TDE}=10^{5.229}\,\msun$, with
$D_{\rm TDE}=264$~Mpc. We also shift the XMM1 energies to the source frame,
$E_{\rm rest}=(1+z)E_{\rm obs}$. The disc luminosities of GX~339$-$4 and
XMM1 are $2.13\times10^{38}$ and $2.04\times10^{43}$~erg~s$^{-1}$, giving
$A=9.60\times10^4$ and $b=0.1353$. For 4U~1543$-$47,
$L_{\rm disc,iso}=6.53\times10^{38}$~erg~s$^{-1}$ gives $A=3.125\times10^4$
and $b=0.09906$.}

\fykred{Fig.~\ref{fig:xmm1_gx_comparison} shows the result. The scaled
GX~339$-$4 disc has a temperature of 0.112~keV, about 11 per cent below
the XMM1 rest-frame temperature of 0.126~keV, without any separate alignment
of the peaks. 4U~1543$-$47 scales to 0.0860~keV, with a disc peak at
0.203~keV, 31 per cent below that of XMM1 at 0.297~keV. All three spectra are clearly
disc dominated, with weak hard tails of different slopes and
normalizations. Thus, at $M\sim10^5\,\msun$, XMM1 looks like a standard
XRB soft state. In XRBs such tails are attributed to non-thermal
Comptonization or to a corona covering only part of the disc
\citep{Done2007}, which we discuss for XMM1 in
Section~\ref{sec:quasi_steady}.}

\fykred{As in the AGN--XRB comparisons of
\citet{Middleton2009Scaling,Jin2021Scaling}, this transformation is
phenomenological: it assumes the adopted masses and distances and a common
disc geometry and colour correction. It is not an independent mass
measurement and does not require equal Eddington ratios. Residual
temperature differences can come from any of these, or from inclination
and spin, and the 4U~1543$-$47 offset also depends on extrapolating both
disc peaks below their fitted energy ranges. Only the continuum is meant
to scale; coronal electron temperatures and atomic line energies need not
follow the disc.}

\section{\texorpdfstring{Testing the host-based mass with \texttt{optxagnf}}{Testing the host-based mass with optxagnf}}
\label{sec:optxagnf_mass}

\fykred{The comparison in Section~\ref{sec:xrb_comparison} assumes the low
mass. At the host-galaxy mass the disc is much cooler, but it can still
contribute to the soft X-ray band through warm Comptonization, as in AGN.}
We test this interpretation with
\texttt{optxagnf} \citep{Done2012Optxagnf}, which assigns the accretion power
inside $r_{\rm cor}$ to warm and hot Comptonization and emits a
colour-corrected thermal spectrum outside $r_{\rm cor}$.
\fykold{We fit this model to the X-ray data of XMM1, s2 and s5 with the
black hole mass fixed at the host-galaxy value of $10^{7.7}\,\msun$, and
also fit XMM1 with the mass free. We use the same X-ray channels and
grouping as in Section~\ref{sec:spectral_evolution}, with \texttt{wilm}
abundances, \texttt{vern} cross-sections and only Galactic absorption
($N_{\rm H,Gal}=1.15\times10^{20}\,\mathrm{cm}^{-2}$) and reddening
($E(B-V)=0.020$, consistent with this column for the mean Galactic
gas-to-reddening relation of \citealt{Bohlin1978}). We set $D=264$~Mpc,
$z=0.059$, $a_*=0$ and $\Gamma=2.1$ for the hot Comptonization, and fit
for the Eddington ratio, $r_{\rm cor}$ ($\leq100\,r_g$), the fraction of
the power below $r_{\rm cor}$ which goes into the hot Comptonization,
$f_{\rm pl}$, and the temperature, $kT_{\rm e}$, and optical depth,
$\tau$ ($\leq100$), of the warm Comptonization.}

\fykold{The outer disc radius has almost no effect on the X-rays, but it
sets how much optical/UV emission comes from the outer disc. The default
of $r_{\rm out}=10^5\,r_g$ is not appropriate for a TDE, where the debris
forms a much more compact disc, so we instead fix
$\log(r_{\rm out}/r_g)=2.1$ (i.e.\ $r_{\rm out}\simeq126\,r_g$), below the
default range of \texttt{optxagnf}. This is an assumption rather than a
measurement, but it does not change the X-ray fits, which give the same
$\chi^2$ as with $r_{\rm out}=10^5\,r_g$.}

\fykold{We do not fit the host-subtracted optical/UV data
(Section~\ref{sec:ouv_data}), but instead extrapolate the X-ray fits down
to these energies. These data include any reprocessed emission as well as
the emission from the disc, so they are an upper limit to the disc
emission, and their small statistical errors would otherwise pull the
continuum away from the X-ray data in a joint fit.}

\fykold{Fig.~\ref{fig:optxagnf_mass}a shows that the XMM1 X-ray spectrum
can be fit at the host-galaxy mass, with $\chi^2/\mathrm{d.o.f.}=37.15/31$.
The soft X-rays are then produced by the warm Comptonization
($kT_{\rm e}=0.130$~keV, $\tau=23$), with $r_{\rm cor}$ at its upper limit
of $100\,r_g$, while the hot Comptonization carries only
$f_{\rm pl}\simeq0.01$ of the power, at a total $L/\ledd\simeq0.025$.
Fig.~\ref{fig:optxagnf_mass}b shows that the same data are fit equally
well with the mass free, giving $\chi^2/\mathrm{d.o.f.}=36.39/30$ for
$M\simeq2.8\times10^5\,\msun$. The soft X-rays are then dominated by the
disc, with $r_{\rm cor}\simeq19\,r_g$, $kT_{\rm e}=0.132$~keV, $\tau=30$ and
$f_{\rm pl}\simeq0.12$, at $L/\ledd\simeq0.7$. Thus the X-ray spectrum
alone cannot distinguish between the two masses, as the mass is
degenerate with $r_{\rm cor}$ and with the split of the power between the
disc and the warm Comptonization.}

\fykold{The extrapolation of the high mass solution overpredicts the OM
$B$ flux by a factor of $\sim2.5$, while the low mass solution is far
below it, so would require the optical emission to be dominated by
reprocessing \citep[e.g.][]{Qiao2025Early12,Lin2026Outflow}. The Swift spectra show similar behaviour
(Appendix~\ref{app:swift}). A factor of a few is well within the
uncertainties from the assumed outer disc radius, colour temperature
correction and host galaxy subtraction, so the optical/UV data cannot rule
out the host-galaxy mass.}

\fykold{However, the high mass solution looks nothing like the spectrum of
any AGN at a similar Eddington fraction. These have a soft X-ray excess which is at most a
factor of a few above the dominant hard X-ray power law
\citep[e.g.][]{Magdziarz1998,Kubota2018}. Instead, at the host-galaxy
mass, XMM1 would be an extremely soft spectrum, with almost all of the
power in the warm Comptonization and only $\sim1$ per cent 
of the bolometric luminosity in the hot
corona. \fykred{The disc-dominated Swift stack s2 needs a similar spectrum
at this mass (Appendix~\ref{app:swift}).} By contrast, at
$M\sim10^5\,\msun$ \fykred{XMM1} is a near-Eddington,
disc-dominated spectrum, very like the soft states of black hole binaries
(Section~\ref{sec:xrb_comparison}). It is this spectral shape, rather
than the fit statistic, which argues against the host-galaxy mass.}

\section{Discussion}
\label{sec:discussion}

\begin{figure*}
  \centering
  \includegraphics[width=0.98\textwidth]{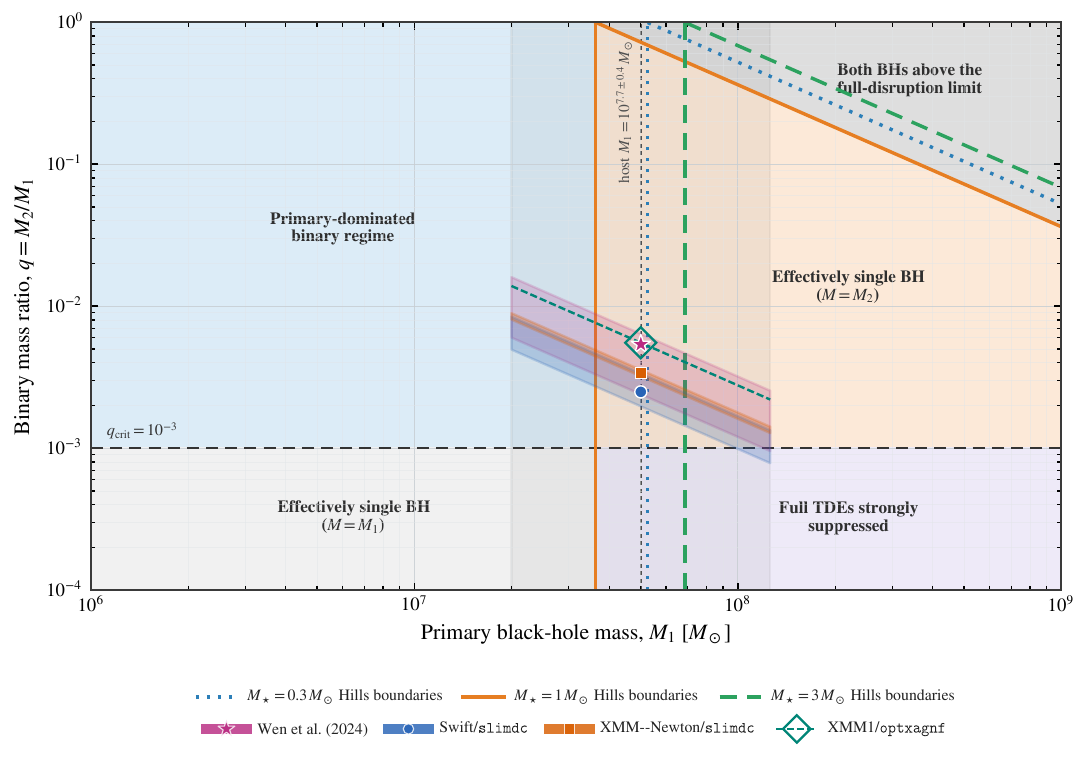}
  \caption{Full-disruption regimes in the plane of primary mass
  $M_1$ and mass ratio $q=M_2/M_1$, after \citet{Ryu2022Binary}. The
  shading is for a $1\,\msun$ main-sequence star
  ($\widehat M_{\rm H}=3.63\times10^7\,\msun$) and $q_{\rm crit}=10^{-3}$.
  Each coloured curve shows the Hills limits of the primary (vertical,
  $M_1=\widehat M_{\rm H}$) and the secondary (diagonal,
  $qM_1=\widehat M_{\rm H}$) for a star of 0.3, 1 or $3\,\msun$, with the
  stellar-structure corrections of
  \citet{Ryu2020Observable,Ryu2020Simulation}. The grey band is the host
  mass, $M_1=10^{7.7\pm0.4}\,\msun$ \citep{Wevers2020MSigma}. The magenta,
  blue and orange bands combine this range with the secondary masses of
  \citet{Wen2024AT2018fyk4} and our Swift and XMM--Newton \texttt{slimdc}
  fits, with symbols at the central values. The blue band uses the 90 per cent mass interval from Swift s1--s3 and the orange band the XMM $1\sigma$ mass error. The open teal diamond and
  dashed line do the same for the low-mass XMM1 \texttt{optxagnf}
  solution, $M_2=2.77\times10^5\,\msun$ (Fig.~\ref{fig:optxagnf_mass}b).
  The bands are not joint confidence regions, and the shading classifies
  outcomes rather than giving event rates.}
  \label{fig:m1q_regime}
\end{figure*}

\subsection[Coronal geometry and the quasi-steady approximation]{\texorpdfstring{\fykred{Coronal geometry and the quasi-steady approximation}}{Coronal geometry and the quasi-steady approximation}}
\label{sec:quasi_steady}

\fykred{The \texttt{slimdc} fits have two main limitations. First, the
model assumes a corona with the same $\beta$ over the whole disc. A weakly
heated corona in this geometry sees abundant disc seed photons and is
strongly Compton cooled, so it cannot produce the weak but relatively flat
tail of XMM1 (Section~\ref{sec:spectral_evolution}), although such tails
are common in XRB soft states (Section~\ref{sec:xrb_comparison}). A
compact or patchy corona intercepts only a fraction of the disc photons,
so its local heating-to-cooling ratio can be much higher than the global
ratio of coronal to disc luminosity \citep[e.g.][]{Done2007};
alternatively, the electrons may be non-thermal. The present fits do not
measure this geometry.}

\fykred{Second, each fit is a steady state. Local changes in the magnetic
field or coronal heating can alter the spectrum quickly, but the
luminosity also changes fast: the Swift visits within s4 and s5 vary by
43--77 per cent rms below 3~keV over a few days, with little change in
spectral shape (Fig.~\ref{fig:rms_comparison}a), and $\dot m$ falls from
5.3 in s7 to below 0.0343 on days 579--614
(Fig.~\ref{fig:parameter_evolution}). In the model both are changes in the
effective accretion rate, so the fits are a sequence of quasi-steady
states, not a time-dependent solution \citep[e.g.][]{Guo2026Light,Guo2026Long} for the interruptions themselves.}

\subsection{Implications for the binary interpretation}
\label{sec:binary_evidence}

\fykred{The X-ray spectra favour an accreting black hole of order
$10^5\,\msun$. The \texttt{slimdc} fits give this mass directly
(Section~\ref{sec:mass}), and at this mass XMM1 looks like an XRB soft
state (Section~\ref{sec:xrb_comparison}), whereas at the host-galaxy mass
it would need a spectrum unlike that of any AGN or XRB at the same
Eddington fraction (Section~\ref{sec:optxagnf_mass}). A binary explains
this mismatch naturally: the host relation traces the dominant central
black hole, while the TDE spectrum traces the member accreting the
debris.}

\citet{Wen2024AT2018fyk4} also identify evidence beyond the X-ray mass.
The UV and X-ray emission both fade sharply and subsequently return,
consistent with an interruption and resumption of the debris supply rather
than simply a change in the X-ray spectral shape. The initial UV decline is
close to $t^{-5/3}$, and a similar decline can describe the rebrightening with
a shifted time origin. Their optical/UV modelling also favours a disrupting
mass of order $10^5$--$10^6\,\msun$, although with substantial uncertainties.
Interpreting the interruption time in a binary model gives a separation of
approximately $6.7\times10^{-3}$ pc and an orbital period of about 7 yr.
These orbital quantities are model-derived, not independently measured.

\fykred{Neither the mass discrepancy nor the interrupted light curve
uniquely establishes binarity. The X-ray fit statistic and the optical/UV
data do not by themselves rule out the host-galaxy mass
(Section~\ref{sec:optxagnf_mass}), and a repeating partial disruption by
a surviving star remains an alternative explanation for the recurrent
activity \citep{Wevers2022Live1,Pasham2024A2,Mummery2026}.}

\subsection{Dynamical consistency of a secondary disruption}
\label{sec:binary}

We next ask whether a disruption by the proposed secondary is dynamically
consistent. Newtonian scattering calculations for hard massive-black-hole
binaries usually favour the primary, particularly at small $q=M_2/M_1$
\citep{Coughlin2017,Darbha2018}. Enhanced disruption probabilities and
modified debris fallback in binary encounters
\citep{CoughlinArmitage2018,Ryu2022Binary} do not by themselves identify
which component produced an observed flare.

AT2018fyk occupies a more specific regime because its putative primary has a
mass of a few $10^7\,\msun$. At these masses the competition between full
disruption and relativistic direct capture becomes decisive. The observable
TDE rate for predominantly low-mass stars decreases substantially above
$10^7\,\msun$ \citep{CoughlinNixon2022}. General-relativistic hydrodynamic
calculations further show that the full-disruption radius depends on internal
stellar structure rather than only on the mean stellar density
\citep{Ryu2020Observable,Ryu2020Simulation}. Thus a high-mass primary can be
inefficient at producing observable full disruptions while a much lower-mass
secondary remains an effective disruptor.

We make this comparison explicit in Fig.~\ref{fig:m1q_regime}. For a star of
mass $M_\star$ and radius $R_\star$, the non-spinning full-disruption Hills mass
$\widehat M_{\rm H}$ is obtained by equating the physical tidal radius
$\Psi_\star R_\star(M_{\rm BH}/M_\star)^{1/3}$ to the Schwarzschild radius,
giving
\begin{equation}
 \widehat M_{\rm H}(M_\star)=
 \left(\frac{\Psi_\star R_\star c^2}{2G}\right)^{3/2}M_\star^{-1/2}.
 \label{eq:hills_mass}
\end{equation}
Using the stellar-structure correction of \citet{Ryu2020Observable} and the
main-sequence radii $R_\star/R_\odot=0.30$, 1.00 and 2.40 for
$M_\star/M_\odot=0.3$, 1 and 3 gives
$\widehat M_{\rm H}=5.25\times10^7$, $3.63\times10^7$ and
$6.86\times10^7\,\msun$, respectively. Their non-monotonic ordering reflects
the stellar-structure correction in equation~\eqref{eq:hills_mass}.

At the central host estimate, $M_1=10^{7.7}\,\msun$, the solar-mass boundary
places the primary just inside the direct-capture-dominated side of the map,
whereas the $0.3$- and $3\,\msun$ boundaries \fykrev{lie just above it, so such
stars could still be fully disrupted by the primary}. The conclusion for the
primary is therefore sensitive to stellar structure, host-mass uncertainty and
black-hole spin. By contrast, every proposed $M_2\sim10^5\,\msun$ secondary is
far below its Hills limit. Combining the central host mass with our Swift and
XMM--Newton masses gives \fykred{$q=2.49\times10^{-3}$} and
\fykred{$3.38\times10^{-3}$}, respectively; the \citet{Wen2024AT2018fyk4} value gives
$q=5.39\times10^{-3}$. \fykold{The low-mass XMM1 \texttt{optxagnf} solution in Fig.~\ref{fig:optxagnf_mass}b
 gives $q=5.53\times10^{-3}$ for the same primary mass.} All four central values exceed the schematic
$q_{\rm crit}=10^{-3}$ transition used by \citet{Ryu2022Binary}, although the
broad host-mass uncertainty allows the bands inferred from the Swift fit and
from \citet{Wen2024AT2018fyk4} to extend to this boundary.

The map shows that a secondary disruption is dynamically allowed while
direct capture can suppress observable full disruptions by the primary.
Determining the relative event rates would require a population calculation
including the stellar mass function, binary separation and eccentricity,
relativistic capture, loss-cone supply and survey selection.

\section{Conclusions}
\label{sec:conclusions}

Our analysis of the Swift/XRT and XMM--Newton observations leads to
the following conclusions.

\begin{enumerate}
\item \fykred{The X-ray spectra of AT2018fyk support a TDE on the
lower-mass member of an unresolved massive black-hole binary. Our
\texttt{slimdc} fits give accretor masses of $10^{5.097}\,\msun$
(Swift) and $10^{5.229}\,\msun$ (XMM--Newton), constrained mainly by
the disc-dominated spectra. These are about 2.5~dex below the
host-galaxy $M_{\rm BH}$--$\sigma_*$ estimate of $10^{7.7\pm0.4}\,\msun$.}

\item \fykred{XMM1 is a clean disc-dominated spectrum with a weak
$\Gamma\sim2$ tail. Scaled to $M\sim10^5\,\msun$, the soft state of
GX~339$-$4 lies almost on top of it, and 4U~1543$-$47 has the same shape
with a slightly cooler disc. At the host-galaxy mass, \texttt{optxagnf}
fits the X-ray spectrum equally well, but only with almost all of the
power in warm Comptonization and $\sim1$ per cent in the hot corona at
$L/\ledd\simeq0.025$, unlike any AGN or XRB at this Eddington fraction.
The optical/UV data cannot distinguish between the two masses.}

\item \fykred{\texttt{slimdc} follows the evolution from disc-dominated to
corona-dominated spectra (lower $\beta$ after day $\sim200$) and the
long-term decline. The variability is XRB-like: XMM1 varies by less than
4.5 per cent rms at 0.3--0.7~keV, as expected for a disc-dominated
spectrum, while the rms of XMM2 rises from 19 to 34 per cent with energy
as the corona becomes more important. Swift s4 and s5 vary by 43--77 per
cent rms below 3~keV over a few days, so the accretion rate must change on
these time-scales. The weak, flat tail of XMM1 points to a compact, patchy or
non-thermal corona rather than one covering the whole disc.}

\item \fykred{A disruption by the secondary is dynamically consistent.
The primary lies close to the stellar-structure-dependent Hills boundary,
where direct capture suppresses observable full disruptions, while every
proposed secondary is far below it. Together with the repeated shutoffs
and rebrightening in X-rays and UV, this makes AT2018fyk a good candidate
for a TDE on the secondary of a massive black-hole binary, although a
repeating partial disruption around a single black hole remains a viable
alternative.}
\end{enumerate}

\section*{Acknowledgements}

WC acknowledges support from the China Scholarship Council (CSC).
CD acknowledges support from STFC through grant ST/T000244/1.
EQ acknowledges funding from the
National Key R\&D Program of China
(grant no. 2023YFA1607903), the Strategic Priority Research Programme of the Chinese Academy
of Sciences (grant no. XDB0550200) and the National Natural Science Foundation
of China (grant no. 12333004).
We used ChatGPT and Claude to help write and test code, analyse the data, prepare figures and edit the manuscript.

\section*{Data Availability}

The Swift, NICER and NuSTAR data used in this work are available from
HEASARC; the XMM--Newton data are available from the XMM--Newton Science
Archive. The XSPEC additive table model \texttt{slimdc.fits}, the source
spectral grid \texttt{slimdc.csv}, and usage documentation have been deposited
on Zenodo at
\href{https://doi.org/10.5281/zenodo.22015073}{doi:10.5281/zenodo.22015073}.
The processed spectra are available from the corresponding
author on reasonable request.
The published UVW1 photometry used for
Fig.~\ref{fig:lightcurve}(b) is available at
\href{https://doi.org/10.5281/zenodo.10913475}{doi:10.5281/zenodo.10913475}
\citep{Pasham2024A2}.

\bibliographystyle{mnras}
\bibliography{references}

\appendix

\section{\texorpdfstring{\fykold{Optical/UV photometry and host-galaxy subtraction}}{Optical/UV photometry and host-galaxy subtraction}}
\label{app:host}

\fykred{The UVW1 light curve in Fig.~\ref{fig:lightcurve}(b) is the
host-subtracted Swift/UVOT photometry of \citet{Pasham2024A2}, measured in
a $5^{\prime\prime}$ aperture and dereddened with $E(B-V)=0.011$
\citep{SchlaflyFinkbeiner2011}. We correct it to the $E(B-V)=0.020$ used in
Section~\ref{sec:optxagnf_mass}, which for the \citet{Cardelli1989} law
($R_V=3.1$, as in the \textsc{xspec} \texttt{redden} model) multiplies the
fluxes and errors by 1.057 at 2600~\AA. We plot
$\nu L_\nu=4\pi D_{\rm L}^2\lambda_{\rm eff}f_\lambda$ without rebinning.}

\fykred{For s2 and s5 we use one UVOT orbit with all six filters (UVW2,
UVM2, UVW1, $U$, $B$ and $V$) within each stack, ObsIDs 00010883031 (2018
November 3) and 00095144005 (2019 July 17), so these data are not strictly
simultaneous with the stacked XRT spectra. We measure them with
\texttt{uvotsource} in a $7^{\prime\prime}$ aperture, as used for the host
photometry of \citet{Wevers2021Rapid3}, with local background. For XMM1 we
use the OM $B$ exposures S004--S011 of ObsID 0831790201, measured with
\texttt{omphotom} in its $\sim5.7^{\prime\prime}$ aperture.}

\fykred{We subtract the host SED model of \citet{Wevers2021Rapid3} (their
table~2) in count rate; for OM $B$ we first convert it to the OM response
and aperture, using an optical host template and a PSF-convolved host
profile. The errors include the host, photometric and conversion terms,
but not the host-model covariance between filters, which is not
published.}

\fykred{All eight OM exposures are flagged by the pipeline (e.g.\ bad
pixels, a read-out streak and the extended host), but they agree with each
other ($\chi^2=10.3$ for 7 degrees of freedom), so we use their weighted
mean. The background systematic, from the scatter between three
source-free regions, is common to all exposures, so we add it
(0.053~count~s$^{-1}$) in quadrature to the error of the mean
(0.021~count~s$^{-1}$). The OM point is still subject to instrumental and
host-model systematics. To compare with the X-ray fits, we fold the models
through each filter response, keeping negative net rates.}

\section{\texorpdfstring{\fykold{Swift s2 and s5 at the host-galaxy mass}}{Swift s2 and s5 at the host-galaxy mass}}
\label{app:swift}

\begin{figure*}
  \centering
  \includegraphics[width=0.92\textwidth]{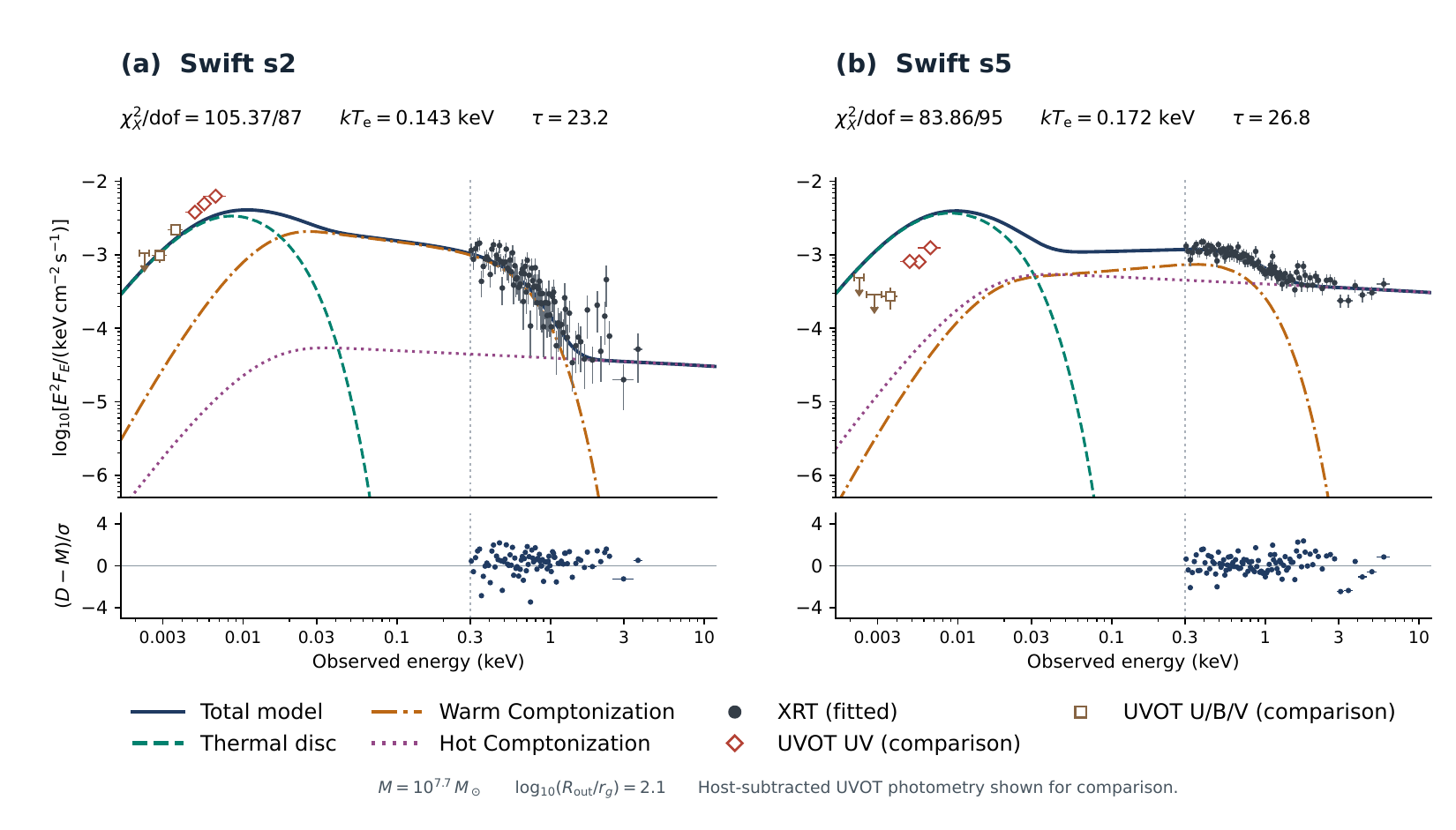}
  \caption{As Fig.~\ref{fig:optxagnf_mass}a, for the Swift/XRT
  stacks (a) s2 and (b) s5 at the host-galaxy mass. Only the XRT data are
  fitted. Open red diamonds (UV filters) and brown squares ($U$, $B$, $V$)
  show the host-subtracted UVOT photometry from one orbit within each
  stack; points below $2\sigma$ are plotted as upper limits at
  $\max(0,R_{\rm net})+2\sigma$.}
  \label{fig:swift_optxagnf}
\end{figure*}

\fykred{Fig.~\ref{fig:swift_optxagnf} applies the same test to the Swift
s2 and s5 stacks: we fit only the XRT data at the host-galaxy mass, with
$\Gamma=2.1$ and $\log(r_{\rm out}/r_g)=2.1$, and compare the
extrapolation with the host-subtracted UVOT photometry
(Appendix~\ref{app:host}). Both fits are acceptable, with
$\chi^2/\mathrm{d.o.f.}=105.37/87$ for s2 ($L/\ledd\simeq0.03$,
$r_{\rm cor}\simeq27\,r_g$) and $83.86/95$ for s5 ($L/\ledd\simeq0.03$,
$r_{\rm cor}\simeq24\,r_g$), the same as for $r_{\rm out}=10^5\,r_g$.}

\fykred{For s2 the extrapolation agrees with all five detections to within a factor of two
and lies below the $V$-band upper limit. It underpredicts the UV fluxes by a factor of 1.5--2. For s5 it
overpredicts the UV by a factor of $\sim3$ and $U$ by $\sim6$, but this
depends on the split of the power between the disc and the
Comptonization, which the X-rays do not constrain: an equally good fit,
with $r_{\rm cor}=100\,r_g$ and $L/\ledd\simeq0.015$, is within a factor
of 1.4 of the UV filters. As for XMM1, the optical/UV data cannot rule out
the host-galaxy mass.}

\fykred{The spectral shapes are more telling. For the disc-dominated s2,
as for XMM1, almost all of the power inside $r_{\rm cor}$ goes into the
warm Comptonization ($f_{\rm pl}\simeq0.06$), unlike AGN at this Eddington
fraction (Section~\ref{sec:optxagnf_mass}). For the corona-dominated s5,
the hot Comptonization takes about 60 per cent of this power
($f_{\rm pl}\simeq0.6$), so its shape alone does not distinguish between
the two masses. The argument against the host-galaxy mass therefore rests
on the disc-dominated spectra, which also set the \texttt{slimdc} mass
(Section~\ref{sec:mass}).}

\end{document}